\documentclass{optica-article}

\usepackage{opticajournal} 

\articletype{Research Article}

\begin{document}

\title{Automated Design and Etch-Length Equalisation of Suspended Membrane Structures for Transfer-Printed Photonic Devices}

\author{
    Sean P. Bommer,$^{1,*}$
    Elise A. B. Burns,$^{1}$
    Michael J. Strain$^{1}$
}

\affil{
    $^1$Institute of Photonics, Department of Physics,
    University of Strathclyde, Glasgow G1 1RD, United Kingdom
}

\email{*sean.bommer.2014@uni.strath.ac.uk}

\begin{abstract}
Transfer printing enables heterogeneous integration of photonic materials and devices, but the suspended membranes required for transfer are typically designed on a device-by-device basis, limiting fabrication of dissimilar devices using a common release process. Here, we introduce a fabrication-aware methodology for predicting and engineering membrane release directly from device layout. An Effective Etch Length (EEL) enables automated etch-hole placement across different device geometries and membrane footprints. Experiments on membranes containing grating couplers, Mach-Zehnder interferometers, ring resonators and spiral waveguides demonstrate closely matched under-etch progression and near-simultaneous release, providing a scalable route to batch fabrication of transfer-printed photonic devices.
\end{abstract}

\section{Introduction}
The increasing maturity of photonic integrated circuitry (PIC) has been accompanied by the development of sophisticated computer-aided design (CAD) tools capable of generating complex PICs with foundry-compatible workflows. These design environments provide standardised libraries of photonic components, automated verification tools and process design kits that enable rapid development of large-scale photonic systems\cite{dikshit_design_2023}. As a result, monolithic photonic platforms such as silicon and silicon nitride have benefited from significant reductions in design tool complexity and manufacturing turnaround times \cite{siew_review_2021, boes_hybrid_2025}. However, despite these advances, monolithic integration remains fundamentally constrained by the material properties of the underlying platform, limiting the performance that can be achieved for applications requiring a co-integration of functions, for example the scale and complexity of low-loss Photonic Integrated Circuits (PICs), together with active optoelectronic devices including lasers and detectors or specialised non-linear or quantum photonic devices.

To overcome these limitations hybrid and heterogeneous integration techniques have been developed to combine materials and devices that cannot be realised on a single substrate. Hybrid and heterogeneous photonic integration spans approaches operating at several levels of assembly. Mature chip-to-chip techniques, including butt-coupling and flip-chip integration, combine separately fabricated devices but typically offer limited integration density \cite{weninger_advances_2026, son_high-efficiency_2017}. Die- and wafer-bonding approaches enable higher-accuracy integration of additional material layers onto a base photonic platform, including subsequent fabrication of devices within the bonded material \cite{roelkens_wafer_2008, roelkens_iii-vsi_2007}, but limit the number of material platforms that can be co-integrated. At the device level, heterogeneous assembly provides further flexibility by allowing individual components to be fabricated, selected and positioned independently before integration with the host photonic circuit \cite{roelkens_present_2024}. Transfer Printing (TP) has emerged as an important heterogenous integration technology for the next-generation of photonic systems. TP allows for the deterministic pick and place of photonic device layers onto non-native substrates with ultra-high precision. This enables the efficient integration of materials with specific optical characteristics onto semiconductor platforms without the challenges presented in growth and hybrid integration techniques \cite{corbett_transfer_2018, roelkens_present_2024, chen_micro-transfer_2026}. This deterministic transfer is enabled by tool heads typically fabricated using soft-lithography techniques most commonly using Polydimethylsiloxane (PDMS). This material exhibits reversible adhesion properties based on tool velocity \cite{meitl_transfer_2006, kim_kinetically_2009, roelkens_present_2024}, enabling pick up and placement of devices using fast and slow interactions respectively. This technique has demonstrated successful integration of lasers, modulators, detectors and nonlinear optical components onto host PICs \cite{roelkens_present_2024, chen_micro-transfer_2026, niels_advances_2026}.

The transfer printing process generally requires devices to be fabricated in a suspended membrane format that permit selective release from the donor substrate. These structures commonly comprise a transferable coupon, mechanical anchors, etching holes, border regions and one or more embedded photonic devices \cite{gomez_micro_nodate, ocallaghan_comparison_2017}. During fabrication, a sacrificial layer beneath the membrane is selectively removed, leaving the coupon suspended above the substrate while remaining mechanically attached through engineered anchor structures. A transfer-printing stamp can then detach the coupon from the donor wafer and transfer it to a target substrate. Although this approach has enabled a broad range of heterogeneous photonic demonstrations, the design of suspended membrane structures remains largely bespoke and highly dependent on material platform and membrane release process.

\begin{figure}
    \centering
    \includegraphics[width=0.75\linewidth]{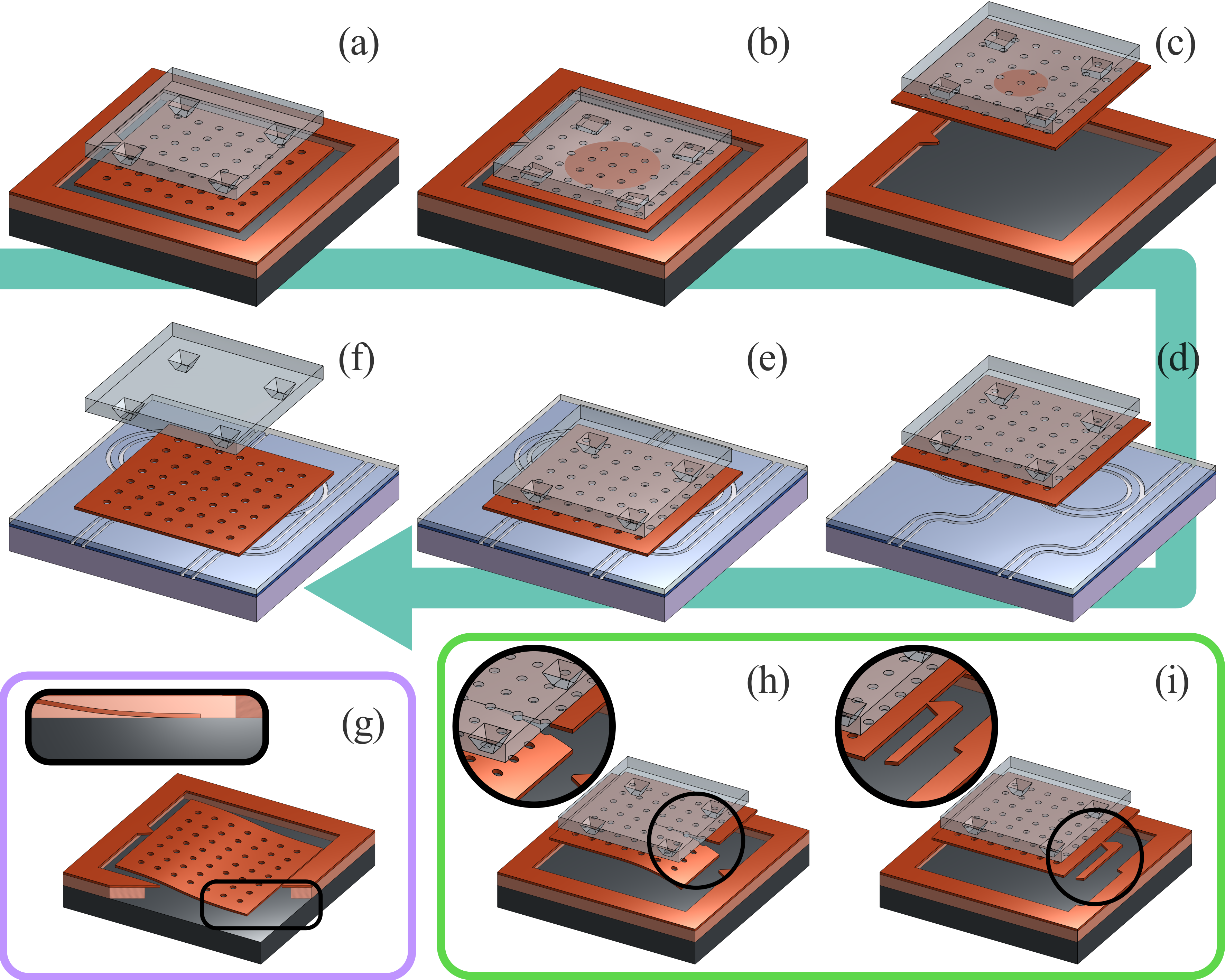}
    \caption{Schematic showing the transfer print process and failure modes. (a) Alignment of PDMS stamp to membrane coupon. (b) Hard contact of PDMS to coupon surface to enable large contact area by collapsing protrusions on stamp. (c) Fast lifting of stamp to break the anchor geometry. (d) Alignment of coupon to target PIC, whilst stamp geometry relaxes to a low contact area regime. (e) Soft contact of coupon onto surface, without collapse of protrusions. (f) Slow lifting of stamp to allow release of coupon. (g) Collapse of coupon onto wafer substrate, potentially preventing pick up due to high adhesion between surfaces. (h) Fracture of coupon due to force from anchor propagating across hole geometries. (i) Border fracture, over etching of SEL under the border prevents forces from being concentrated at anchor's designed fracture point.}
    \label{fig:Transfer process}
\end{figure}

Unlike conventional integrated photonics, there is currently no widely adopted design framework for the generation and optimisation of transfer-printable membrane geometries. Instead, membrane layouts are typically developed on a case-by-case basis, resulting in considerable variation in coupon architectures, anchor geometries and release strategies between research groups. For example, racetrack-style membrane geometries have been demonstrated for minimising membrane surface areas for resonator devices \cite{de_jaeger_compact_2025}, while Li \textit{et al.} employed photoresist-based anchors for the release and transfer of LNOI devices \cite{li_photonic_2022}. Alternative approaches have been reported by by which the transferable structure is divided into distinct adhesion and waveguide regions \cite{tao_single-photon_2025}, or where the anchors connect the transferable membrane to the underlying substrate layer \cite{maeda_micro-transfer_2025}, allowing for ease of release and prevention of undercutting of surrounding regions. These examples illustrate the range of membrane architectures that have emerged independently for different material platforms, devices and transfer-printing processes.

Despite these architectural differences, transfer-printable membranes face a common set of design constraints associated with mechanical stability, release and reliable pickup. 
Under-etching presents a challenge, particularly when introducing new device geometries, since membrane release depends strongly on the placement of etching holes, the geometry of the suspended region and the embedded photonic structure itself \cite{zhao_sacrificial_2021, sjodin_nanomembrane_2025}. Poorly optimised layouts can therefore result in excessive release times, membrane collapse, mechanical fracture or inconsistent anchor behaviour during pickup, highlighted in Fig. ~\ref{fig:Transfer process} (g-i). These considerations become increasingly important as membrane thickness and rigidity is reduced. 

A related challenge arises when membranes sharing the same architecture span substantially different lateral footprints. In foundry and multi-project wafer processes, a common coupon and anchor design may need to accommodate photonic devices ranging from compact components to larger circuits. Differences in membrane footprint can produce significant variations in etch propagation distance and, consequently, the time required for complete release. A hole-placement strategy optimised for a small membrane may therefore be unsuitable for a geometrically similar, but substantially larger, structure. 
Existing etching-hole placement strategies typically focus on minimising release time for individual geometries, rather than equalising release behaviour across families of membranes with different footprints.

In this work, we present a fabrication-aware design framework for Suspended Membrane Structures (SMSs) intended for transfer-printed photonic devices. First, a standardised architecture for SMSs is introduced that breaks down membrane layouts into reusable design components. Second, a quantitative metric termed the Effective Etch Length (EEL) is developed to characterise the release dynamics of a membrane using Voronoi-based analysis of etching fronts. Third, an automated etching-hole placement algorithm based on Lloyd relaxation is presented that enables fabrication-aware optimisation of arbitrary membrane geometries while preserving photonic device layouts. Finally, a methodology for EEL equalisation is introduced, allowing membrane structures with differing footprints and embedded device geometries to be engineered towards a common release profile, improving compatibility with batch fabrication, foundry manufacturing and large-scale heterogeneous integration workflows.



\section{Suspended Membrane Structures}
Transfer printing requires photonic devices to be fabricated within a suspended structure that permits selective release from a donor substrate while maintaining sufficient mechanical robustness for handling and the transfer print process detailed in Fig.~\ref{fig:Transfer process}. Although a wide variety of transfer-printable geometries have been reported, most can be described using a common set of functional elements.

\begin{figure}[ht]
    \centering
    \includegraphics[width=0.75\linewidth, trim={0 10 0 10}, clip]{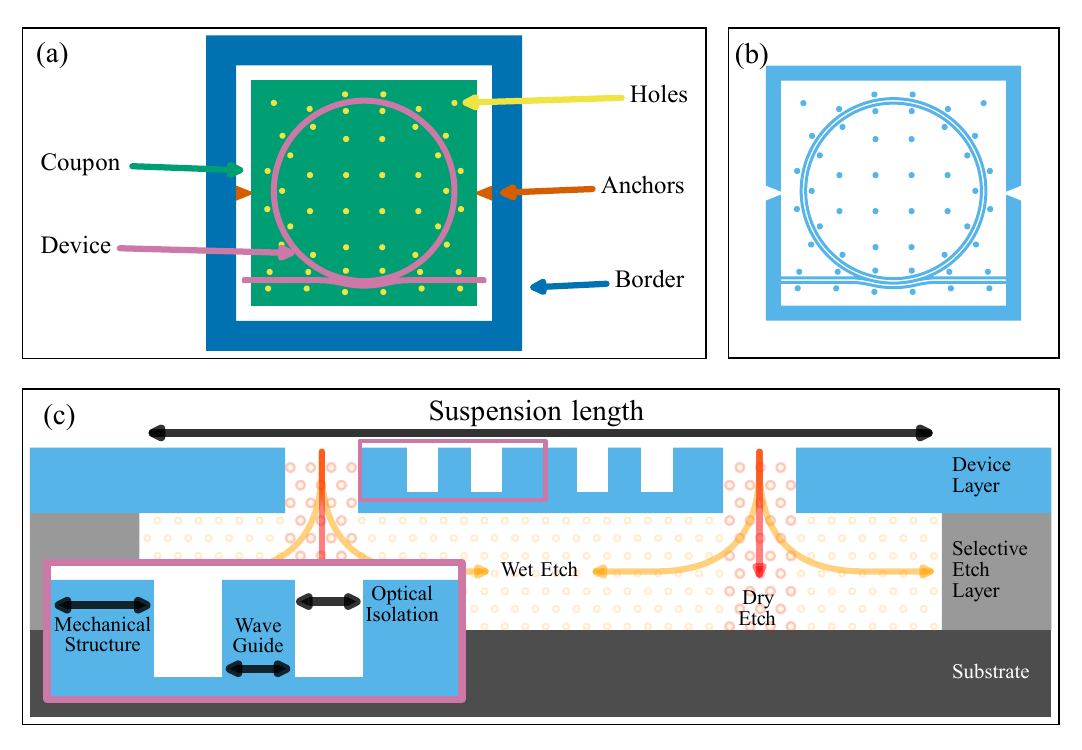}
    \caption{
    Overview of a suspended membrane structure (SMS). (a) SMS component breakdown showing the coupon, border, anchors, device region and etching holes. (b) Combined SMS geometry used during fabrication. (c) Cross-sectional illustration of the release process, showing dry etching of the device layer followed by lateral wet etching of the sacrificial layer to generate a suspended membrane with suspension length (SL).
    }
    \label{fig:sms}
\end{figure}

In this work, the term Suspended Membrane Structure (SMS) is used to describe the collection of geometric features required to generate a transfer-printable coupon. As illustrated in Fig.~\ref{fig:sms}, an SMS comprises five primary components: the coupon, border, anchors, device region and etching holes.

The coupon forms the transferable region of material and contains the embedded photonic device. A surrounding border region provides mechanical support and accommodates anchor structures that retain the coupon on the donor substrate until transfer. Etching holes are distributed throughout the membrane to provide access for the release chemistry and ultimately govern the dynamics of the under-etch process. While the geometry of the embedded device is application specific, the remaining SMS components primarily control release behaviour, mechanical robustness and transfer yield.

This component-based approach enables membrane generation, optimisation and fabrication analysis to be performed independently of the photonic device geometry. Furthermore, it permits the development of reusable design methodologies that can be applied across a wide range of transfer-printing applications.

Among the SMS components, the distribution of etching holes has the greatest influence on release behaviour. In particular, the time required to fully release a membrane is governed by the maximum distance an etchant front must propagate beneath the coupon. Quantifying this behaviour is essential for comparing membrane designs and forms the basis of the optimisation framework presented in this work. To address this, a metric termed the Effective Etch Length (EEL) is introduced in the following section.

\section{Effective Etch Length Analysis}
The release dynamics of a suspended membrane structure are strongly influenced by the distance over which the etchant must propagate beneath the coupon during sacrificial layer removal. Although the etch rate is primarily governed by the underlying chemistry \cite{pal2021high, iqbal2024recent}, the total release time is also dependent on the membrane geometry. The coupon footprint is a key design parameter, as it directly affects the suspension length (SL) shown in Fig.~\ref{fig:sms}(c). The SL is commonly used as a proxy for post-release mechanical stability; however, its determination before fabrication becomes less straightforward when etch holes are present. Consequently, coupons with comparable footprints may exhibit markedly different release characteristics due to the constraints imposed by the photonic device layout on etch-hole placement and etchant access pathways. The following section defines an analytical method for estimating the SMS etching characteristics before fabrication. 

Alternative SMS architectures employ sacrificial anchor layers, typically patterned onto the membrane surface, rather than anchors formed monolithically within the device layer \cite{de2016transfer}. This approach allows the surrounding substrate to remain protected during release, limiting under-etch beyond the coupon, while the additional coating and anchor layers can increase structural rigidity and reduce susceptibility to membrane collapse \cite{niels2025centimetre}. Attachment through the deposited anchor material also enables pickup with relatively low mechanical break forces, reducing the risk of fracture or cleavage of the device material \cite{de2016transfer}. Such approaches provide an effective route to robust membrane release where the additional coating and anchor layers are compatible with the device and fabrication process. However, extending this approach to sub-micron membrane structures introduces additional considerations regarding the mechanical stability of the device layer and the complexity of the associated release and resist-based processing steps \cite{xu_transfer_2011, sjodin_nanomembrane_2025} . For these thin-film structures, control of the under-etch remains critical to both membrane stability and reliable release. Other release methodologies have sought to reduce dependence on sacrificial tethers altogether; for example, tether-less transfer-printing approaches using UV-curable dicing tape have been demonstrated as a means of supporting released coupons during pickup and transfer, enabling handling of mechanically fragile structures without conventional tether-based release schemes \cite{wakeel2024tetherless}. Here, we consider the complementary case of monolithically patterned SMS geometries, in which release dynamics and mechanical support can be engineered directly through the geometry of the membrane, border, anchors and etch-hole distribution.

The level of etching isotropy present in the wet etching of the sacrificial layer also plays a large role in the mechanical stability of the SMS. Anisotropic etches can be exploited for their directional etch front propagation to minimise the SL of the SMS. The coupon can be suspended across its shortest dimension by anchors with little under-etch of the surrounding border region \cite{guilhabert_co-integration_2026}. Isotropic etches are not able to benefit from such geometric designs as the etch fronts propagate uniformly through the sacrificial layer.


\subsection{Voronoi Representation of Etching Domains}
During under-etch, each etching hole acts as a local source from which the etchant propagates laterally beneath the membrane. Assuming approximately isotropic etching behaviour, the distance travelled by an etch front provides a first-order approximation of the time required to release a particular region of the membrane.

Two methods of generating etching hole layouts are provided within this toolkit based on techniques found in literature, that serve as the basis for the optimisation processes to follow. The first follows the perimeter of the photonic device exclusion region\cite{stroganov_waveguide_2024, qiao_suspended_2021, gehl_characterization_2021}, with holes placed with a radius and edge-to-edge spacing provided by the user. The second covers the whole of the coupon footprint in a uniform grid of holes with square or hexagonal tiling \cite{zhao_sacrificial_2021, gehl_characterization_2021, li_photonic_2022}. Any holes that would overlap with the exclusion region are removed from the set. For both methods if any holes intersect with a previously generated hole, the newest one is excluded from the set. \label{hole generation} In this work it was found that a combination of these techniques were required to tackle challenges in TP.


To quantify the contribution of individual holes to the accessible etch front area, the membrane is partitioned into a set of etching domains by Voronoi tessellation \cite{du_centroidal_1999, aurenhammerVoronoiDiagramsSurvey1991a} using the geometry of the hole layout as its seed. For a given set of etching hole geometries

\begin{equation}
    H=\{h_1,h_2,\dots,h_n\},
\end{equation}

the Voronoi cell \(V_i\)  associated with hole \(h_i\) is defined as

\begin{equation}
    V_i =
    \left\{
    x \in \Omega :
    d(x,h_i)\le d(x,h_j),
    \quad \forall j\neq i
    \right\},
\end{equation}

where \(\Omega\) denotes the coupon domain and \(d(x,h_i)\) is the minimum Euclidean distance between a point \(x\) and the hole geometry \(h_i\). A visual representation of $V_i$ can be seen in Fig.\ref{fig:EEL extraction}c. Unlike conventional Voronoi constructions that utilise point seeds, the present formulation uses the complete hole geometry, allowing arbitrary hole shapes and sizes to be incorporated without modification to the analysis. This same method is applied to the gap region between the border and the coupon, to account for all sources of etching fronts. The resulting set of Voronoi cells

\begin{equation}
    \mathcal{V}=
    \{V_1,V_2,\dots,V_n\}
\end{equation}

forms a complete partition of the membrane domain, with each cell representing the region of sacrificial material primarily serviced by a single etching hole. The boundaries between neighbouring cells correspond to locations where adjacent etch fronts are expected to meet and therefore define the natural termination points of the local release process.

Figure~\ref{fig:EEL extraction} illustrates the construction of the Voronoi partition and its relationship to the propagation of etch fronts beneath the membrane.

\subsection{Effective Etch Length}
For each Voronoi cell, the characteristic release distance is defined as the maximum distance between the associated hole geometry and any point contained within the cell. This distance is evaluated using the Hausdorff distance\cite{rote_computing_1991}

\begin{equation}
    D_i=d_H(h_i,V_i),
\end{equation}

which may be interpreted physically as the furthest point that an etch front originating from hole \(h_i\) must reach before complete release of the corresponding etching domain can occur.

The collection of \(D_i\) values therefore provides a spatial description of etching performance across the membrane. Regions exhibiting large values of \(D_i\) correspond to local bottlenecks within the release process, whilst smaller values indicate areas where etch fronts have comparatively short propagation distances.

As the overall membrane cannot be fully released until the slowest etching domain has completed, the Effective Etch Length is defined as

\begin{equation}
    EEL=\max_i(D_i).
\end{equation}

\begin{figure}[ht]
    \centering
    \includegraphics[width=0.80\linewidth, trim={0 10 0 10}, clip]{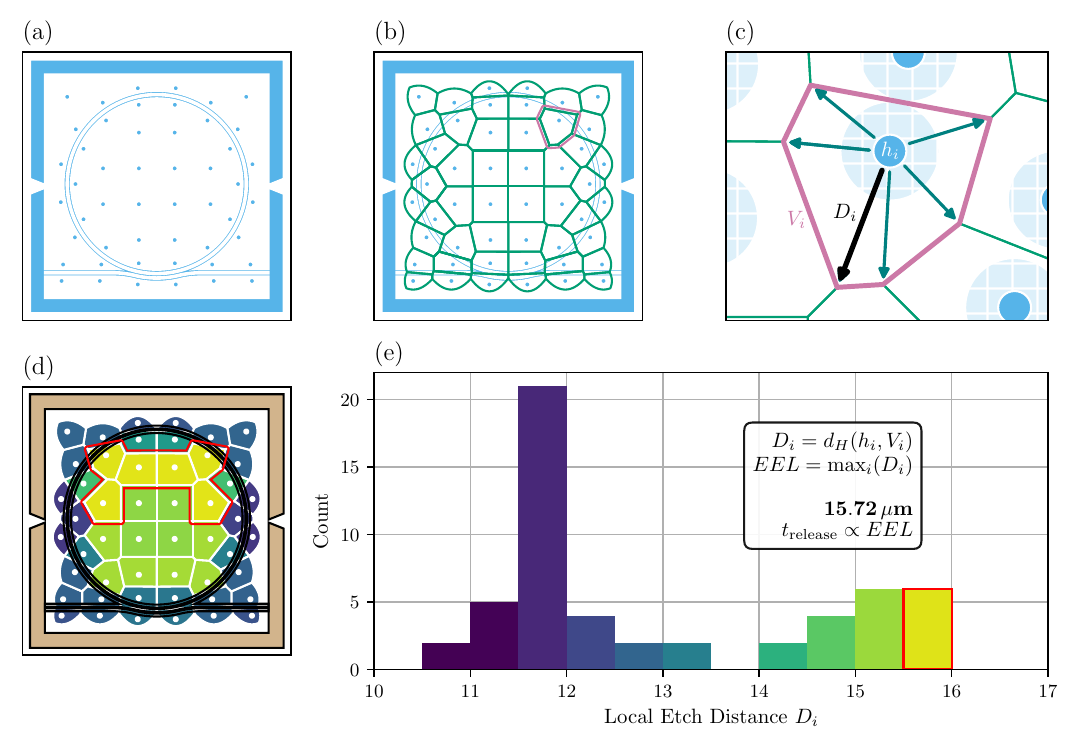}
    \caption{Effective Etch Length (EEL) analysis. (a) Example suspended membrane structure and etching-hole layout. (b) Voronoi tessellation of the membrane, partitioning the release process into individual etching domains. (c) Definition of the local etch distance $D_i$ for a representative Voronoi cell $V_i$ and etching hole $h_i$. (d) Spatial map of local etch distances, highlighting regions that dominate membrane release behaviour. (e) Distribution of $D_i$ values and extraction of the Effective Etch Length, defined as $EEL=\max_i(D_i)$, which represents the limiting etch distance governing membrane release, highlighted in red. Colours of spatial map (d) follow colour values represented in (e)}
    \label{fig:EEL extraction}
\end{figure}

The EEL therefore represents the limiting geometric distance governing membrane release. Under a fixed etching chemistry, the release time is expected to scale approximately with EEL, making it a convenient metric for comparing different suspended membrane structures and identifying regions of sub-optimal hole placement via visualisation tools demonstrated in Fig. ~\ref{fig:EEL extraction}.

\section{Automated Hole Placement}
The EEL framework introduced in Section~3 enables release behaviour to be quantified directly from membrane geometry. However, for complex photonic devices, manual placement of etching holes rapidly becomes impractical and often produces non-uniform release behaviour. To address this, an automated optimisation procedure based on Lloyd's algorithm \cite{du_centroidal_1999, du_convergence_2006} was developed.

\subsection{Lloyd Relaxation Optimisation}
The optimisation process starts with the generation of two varying sets of hole layouts detailed previously in Section \ref{hole generation}. The first follows the geometry of the photonic device, designated as \textit{fixed} holes forcing them to remain stationary during the optimisation process. The second set of holes are generated by tiling the remaining area of the coupon. These holes are allocated as being \textit{free}, allowing them to change location throughout optimisation.

A Voronoi tessellation is then constructed using the methodology described in Section~3. For each free hole, the centroid of the corresponding Voronoi cell is calculated as


\begin{equation}
    c_i  = \frac{1}{A_i}{\int_{V_i}x\,dA}
\end{equation}

where \(V_i\), \(A_i\) and \(\int_{V_i}x\,dA\) denote the Voronoi cell, its area and the first moment of area, respectively \cite{du_centroidal_1999}. The hole position is then updated according to

\begin{equation}
p_i^{(n+1)}=c_i^{(n)},
\end{equation}

where $p_i^n$ denotes the origin of the hole geometry $h_i$ at iteration $n$. Thus each hole is translated by $p_i^{n+1} - p_i^n$, with the same displacement applied to all vertices of $h_i$

Repeated application of this process causes holes to migrate away from regions of excessive density and towards under-serviced areas of the membrane. Fixed holes act as geometric constraints, ensuring compatibility with the embedded photonic device while allowing the remaining holes to adapt to the release requirements of the structure.

\begin{figure}[ht]
    \centering
    \includegraphics[width=1\linewidth, trim={0 20 0 30}, clip]{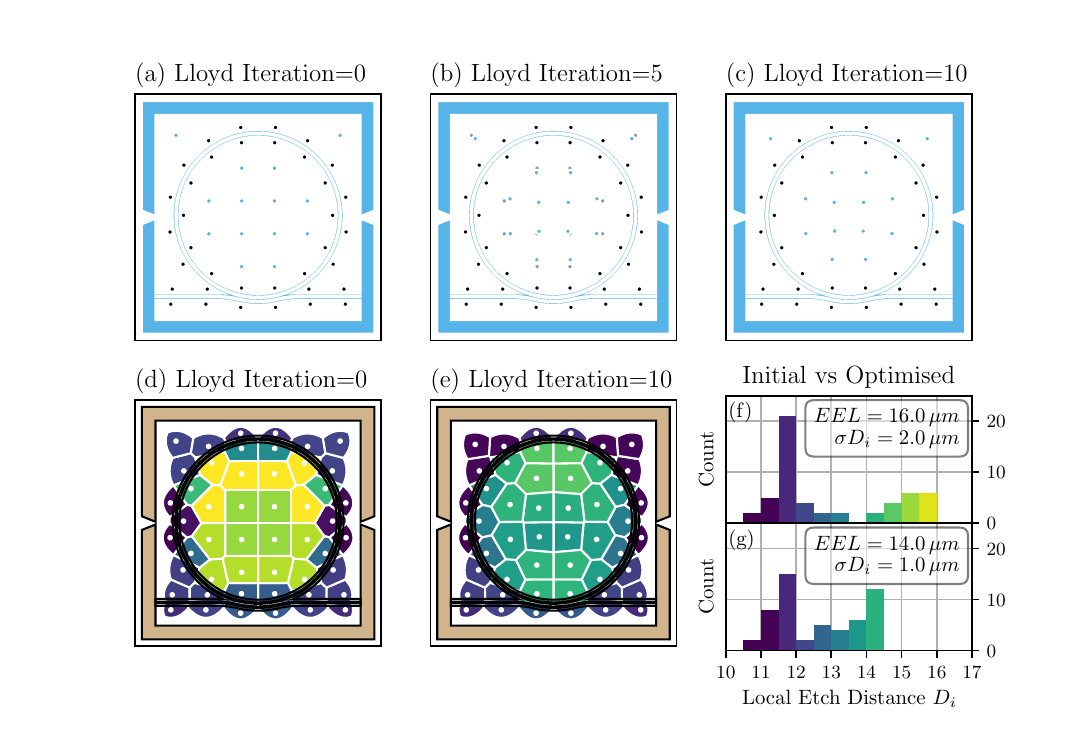}
    \caption{
    \textbf{Automated hole-placement optimisation using Lloyd relaxation.} (a–c) Evolution of etching-hole positions during optimisation. (d,e) Corresponding Voronoi etching domains before and after optimisation. (f,g) Distributions of local etch distances $D_i$ before and after optimisation respectively, demonstrating reduced Effective Etch Length (EEL) and improved uniformity following optimisation. Colours of spatial maps (d, e) follow colour values represented in both (f, g).
    }
    \label{fig:lloyd}
\end{figure}

Optimisation continues until the maximum displacement between successive iterations satisfies

\begin{equation}
    \max_i
    \left(
    \|p_i^{(n+1)}-p_i^{(n)}\|
    \right)
    <
    \epsilon,
\end{equation}

where \(\epsilon\) is a user-defined convergence criterion. Visualisation of this process can be seen in Fig.~\ref{fig:lloyd} where a hole layout for a ring resonator SMS is optimised over 10 iterations.

\subsection{Impact on Release Behaviour}
The optimisation process may be interpreted directly through the EEL framework. Regions exhibiting large values of \(D_i\) correspond to poorly serviced areas of the membrane and naturally attract neighbouring free holes during optimisation. Consequently, hole density increases where release is limited and decreases where etchant access is already sufficient.

The resulting layouts exhibit more uniform etching domains, reduced local bottlenecks and lower EELs whilst remaining compatible with arbitrary photonic device geometries. Furthermore, because optimisation is performed using the same Voronoi framework used to evaluate EEL, the resulting hole layouts provide the basis for the release-sequence engineering and EEL equalisation methodologies introduced in the following sections.

\section{Optimisation of Thin-Film Membrane Structures}
While minimisation of EEL generally reduces release time, thin-film membrane structures introduce additional mechanical constraints that make uniform optimisation insufficient, requiring targeted areas of the coupon to have increased or reduced etching time to promote mechanical support of the structure throughout the etching process.. As membrane thickness decreases, release dynamics become increasingly coupled to structural stability and the optimal membrane design is not necessarily the design exhibiting the lowest EEL.


\subsection{Failure Mechanisms}
Thin-film SMS commonly exhibit three failure mechanisms: collapse, tearing and fracture as demonstrated in Fig. ~\ref{fig:Transfer process} (g-i). Collapse occurs when large unsupported regions of the membrane adhere to the underlying substrate during release. Tearing results from non-uniform under-etch behaviour that produces localised stress concentrations, whilst fracture occurs during pickup due to an over etching of the underside of the border preventing forces from concentrating on the anchor breaking point. Although these failures originate from different physical mechanisms, they are all strongly influenced by the release sequence imposed by the hole layout.

\subsection{Release-Sequence Engineering} \label{release engineering}
The Voronoi-based optimisation framework developed in Section~4 provides a mechanism for controlling release behaviour through local manipulation of etching-hole density. Rather than minimising EEL uniformly across the entire membrane, selected regions may be intentionally assigned larger or smaller etch distances to influence the order in which different areas of the coupon are released.

For example, reducing hole density near coupon corners delays local release and maintains mechanical support during fabrication, reducing the likelihood of collapse. Conversely, increasing hole density around photonic-device trenches promotes more uniform under-etch behaviour and reduces the formation of isolated support regions that contribute to fracture. Similarly, hole placement may be restricted near anchors and coupon borders to preserve mechanical strength during pickup.


Every method of hole layout generation or manipulation always returns a valid hole layout component as detailed in Section 2. This allows for manual manipulation of holes to occur after completion of the automated layout techniques. This includes but is not limited to manual removal or addition of individual holes, replacing hole geometry with another and manual manipulation of hole positions. Tools for selecting holes nearest geometric features of the design are also included, to enable user defined automations. Such as selecting the closest hole to each anchor, and translating it a user defined distance towards the centre of the coupon, to prevent risk of the coupon fracture during pickup.

The resulting methodology extends beyond simple minimisation of release time and provides a method by which membrane design can be treated as a multi-objective optimisation problem involving release behaviour, mechanical robustness and transfer yield simultaneously. While these techniques improve the performance of individual membrane structures, practical fabrication workflows frequently require multiple dissimilar devices to be processed together. The following section introduces an EEL equalisation methodology that enables disparate membrane geometries to be engineered towards a common release profile suitable for batch fabrication.

\section{Effective Etch Length Equalisation for Batch Fabrication}
The optimisation procedures described in the preceding sections focus on the release behaviour of individual suspended membrane structures. While this is sufficient for single-device fabrication workflows, practical heterogeneous integration often requires multiple membrane geometries to be processed simultaneously. In foundry and multi-project wafer environments, devices with substantially different footprints may be fabricated on the same donor wafer, introducing significant variation in release behaviour.

Since membrane release time scales approximately with EEL, the duration of the under-etch process is typically dictated by the slowest releasing structure. As a result, devices with smaller EEL values may become over-etched, whilst larger structures remain only partially released. To address this limitation, a methodology was developed for comparing and equalising release behaviour across disparate membrane geometries.

\subsection{Device-Level Effective Etch Length Analysis}

\begin{figure}[ht]
    \centering
    \includegraphics[width=\linewidth, trim={0 20 0 30}, clip]{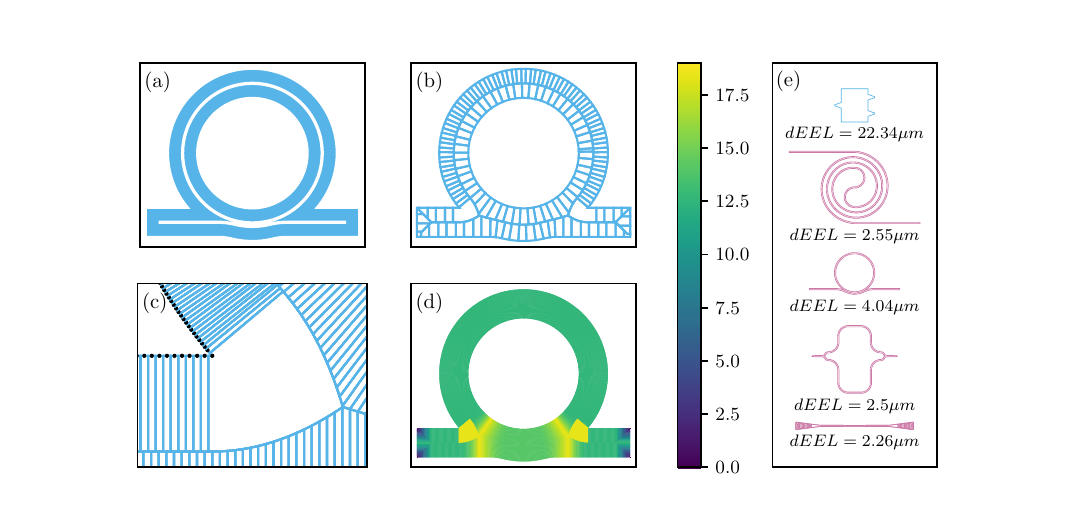}
    \caption{
    Device-level Effective Etch Length analysis. (a) Device exclusion region. (b) Perimeter discretisation (coarse discretisation used for visual clarity). (c) Close up view of discretised region responsible for large dEEL, seed points highlighted in black. (d) Local device etch-distance map and extraction of dEEL. (e) Selection of various Photonic device geometries and their respective dEEL values. Designs in purple share dEEL values that are compatible whilst the blue MMI component is incompatible with the other etch rates.
    }
    \label{fig:deel}
\end{figure}

While EEL provides a useful metric for analysing complete SMSs, the embedded photonic device often contributes significantly to the overall release behaviour. Large trench networks, isolated features and extended waveguide paths can introduce local restrictions on etchant propagation that persist regardless of the surrounding membrane design.

To provide a computationally efficient estimate of device-induced release behaviour, a device-level Effective Etch Length metric (dEEL) was developed. The perimeter of the device exclusion region is first discretised into a set of ordered seed points

\begin{equation}
P=\{p_1,p_2,\dots,p_n\},
\end{equation}

with a typical sampling interval of \(0.5~\mu\mathrm{m}\). A Voronoi tessellation is generated using these seeds, where any portion of the cell not within the device exclusion region is removed via Boolean subtraction.

For each perimeter point, the Hausdorff distance of the point and its corresponding cell can now be taken. This distance now approximates a segment of the etch front originating from the exterior of the exclusion region inwards, such that

\begin{equation}
    D_i^{\mathrm{device}}
    =
    d_H(p_i,V_i^{\mathrm{exclusion}}),
\end{equation}

where \(V_i^{\mathrm{exclusion}}\) denotes the associated cell within the bounds of the exclusion region. The device-level EEL is then defined as

\begin{equation}
    dEEL =\max_i\left(D_i^{\mathrm{device}}\right).
\end{equation}

The resulting metric enables photonic devices to be compared independently of their surrounding membrane architecture and provides a rapid means of identifying devices likely to exhibit similar release requirements. Devices with comparable dEEL values are expected to require less SMS-level optimisation to achieve a common fabrication process.

\subsection{Effective Etch Length Equalisation}
Following device-level analysis, membrane structures are generated and optimised towards a common release profile. Rather than minimising the EEL of each structure independently, a target value $EEL_{\mathrm{target}}$ is specified for a collection of membrane designs. The optimisation objective becomes

\begin{equation}
    |EEL_i-EEL_{\mathrm{target}}|<\epsilon,
\end{equation}

where \(\epsilon\) is a user-defined tolerance.
Utilising the techniques described in section \ref{release engineering}, it is possible to manipulate dissimilar coupon geometries towards a common release time.



\subsection{Equalisation of Dissimilar Coupon Geometries}
\begin{figure}[ht]
    \centering
    \includegraphics[width=0.9\linewidth]{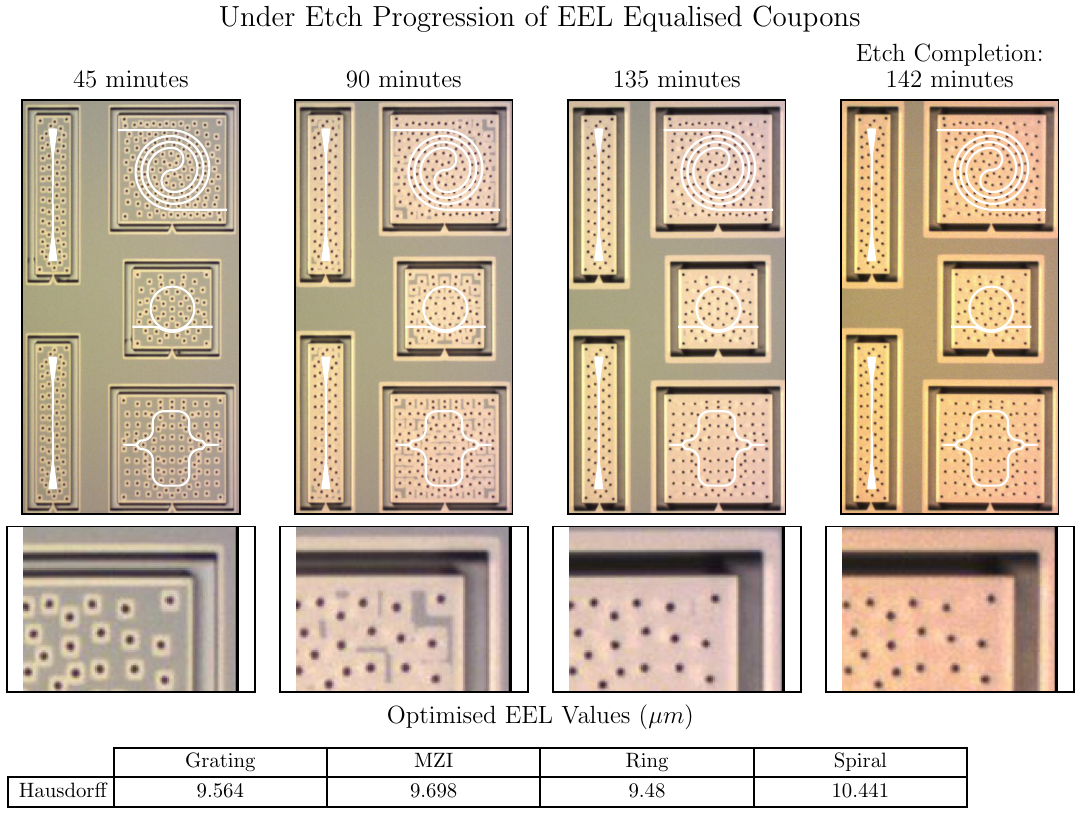}
    \caption{Experimental under-etch progression of EEL-equalised suspended membrane structures containing grating coupler, Mach-Zehnder, ring resonator and spiral waveguide devices after 45, 90, 135 and 142 minutes of etching, waveguide geometries are overlaid on the microscope images as white tracks.  The bottom row of images shows zoomed sections with colour variations indicating the progress of the etch front under the membrane.   Despite significant differences in device geometry, all structures exhibit similar release progression and approach complete release simultaneously. The table lists the final optimised EEL values obtained using the Hausdorff etch-distance metric.
    }
    \label{fig:equalisation}
\end{figure}

Figure~\ref{fig:equalisation} illustrates the equalisation process applied to a representative collection of membrane structures. Despite substantial variation in coupon footprint and embedded device geometry, local etching domains can be modified such that all structures converge towards a common EEL.

Each device included in this set represents standard optical components used throughout PIC research and consist of Grating Couplers, Spiral Waveguides, Ring Resonators and Mach Zehnder Interferometers. As such this set of devices is commensurate to the layout constraints expected across the field whilst demonstrating compatible dEELs.

Fabrication was performed on an Al$_{0.3}$Ga$_{0.7}$As (230 nm)/Al$_{0.7}$Ga$_{0.3}$As (2 $\mu m$)/GaAs heterostructure, with the 2-$\mu m$-thick Al$_{0.7}$Ga$_{0.3}$As layer forming the suspended membrane. The lower-Al-content Al$_{0.3}$Ga$_{0.7}$As layer served as a protective cap to limit oxidation of the high-Al-content membrane layer. Fabrication began with the deposition of a SiO$_2$ hard mask by Plasma-Enhanced Chemical Vapour Deposition (PECVD), followed by direct-write laser lithography to define the membrane and etch-hole pattern. The exposed SiO$_2$ was subsequently patterned by reactive-ion etching (RIE), after which the remaining photoresist was removed. The membrane geometry was then transferred into the III-V heterostructure by inductively coupled plasma reactive-ion etching (ICP-RIE). Following dry etching, the SiO$_2$ hard mask was removed using a buffered oxide etch. Finally, the membranes were released by wet etching in a citric acid/hydrogen peroxide solution. Owing to the etch selectivity, the underlying GaAs and lower-Al-content Al$_{0.3}$Ga$_{0.7}$As layers were removed while the high-Al-content Al$_{0.7}$Ga$_{0.3}$As membrane layer was retained, resulting in a suspended membrane structure. The lower-Al-content Al$_{0.3}$Ga$_{0.7}$As layer was etched completely within the first 10 minutes of wet-etching due to the high surface area exposed to the etchant. 


Because EEL acts as a geometry-dependent approximation of release time, equalised structures approach complete release over a similar under-etch duration. This enables disparate membrane geometries to share a common fabrication process despite significant differences in device topology and coupon dimensions.

\subsection{Implications for Foundry Fabrication}
The equalisation methodology provides a practical route towards batch fabrication of heterogeneous membrane libraries. Instead of requiring geometry-specific under-etch processes, devices with differing footprints can be engineered to share a common release profile, reducing process variation and simplifying fabrication development.

More broadly, the framework transforms etching holes from purely functional release features into design parameters that can be used to tailor membrane behaviour. Combined with the device-level dEEL analysis, this enables release compatibility to be assessed prior to membrane generation and subsequently refined through SMS-level optimisation. Such capability is particularly valuable for foundry-based transfer-printing workflows, where large numbers of dissimilar devices must be fabricated simultaneously using a common process flow.

\section{Isotropic approximation of anisotropic etch fronts}
The proposed optimisation framework relies on the assumption that membrane release behaviour can be represented using geometry-derived etch propagation distances. To enable efficient evaluation of large membrane layouts, the framework models under-etch propagation using circular etch fronts originating from each etching hole. While this assumption is reasonable for some sacrificial layers including amorphous materials (e.g. buried oxide cladding in SOI platforms), other materials, including III-V semiconductors may exhibit crystallographically defined etch fronts.  Where the major etch axes have similar propagation rates, the isotropic assumption may still be useful.  However, for highly anisotropic etch rates, for example KOH based etching of silicon substrates \cite{zhang_ingaas_2015, kelly_anisotropy_2005}, the model could be modified to account for these geometric factors.  

\begin{figure}[ht]
    \centering
    \includegraphics[width=0.9\linewidth]{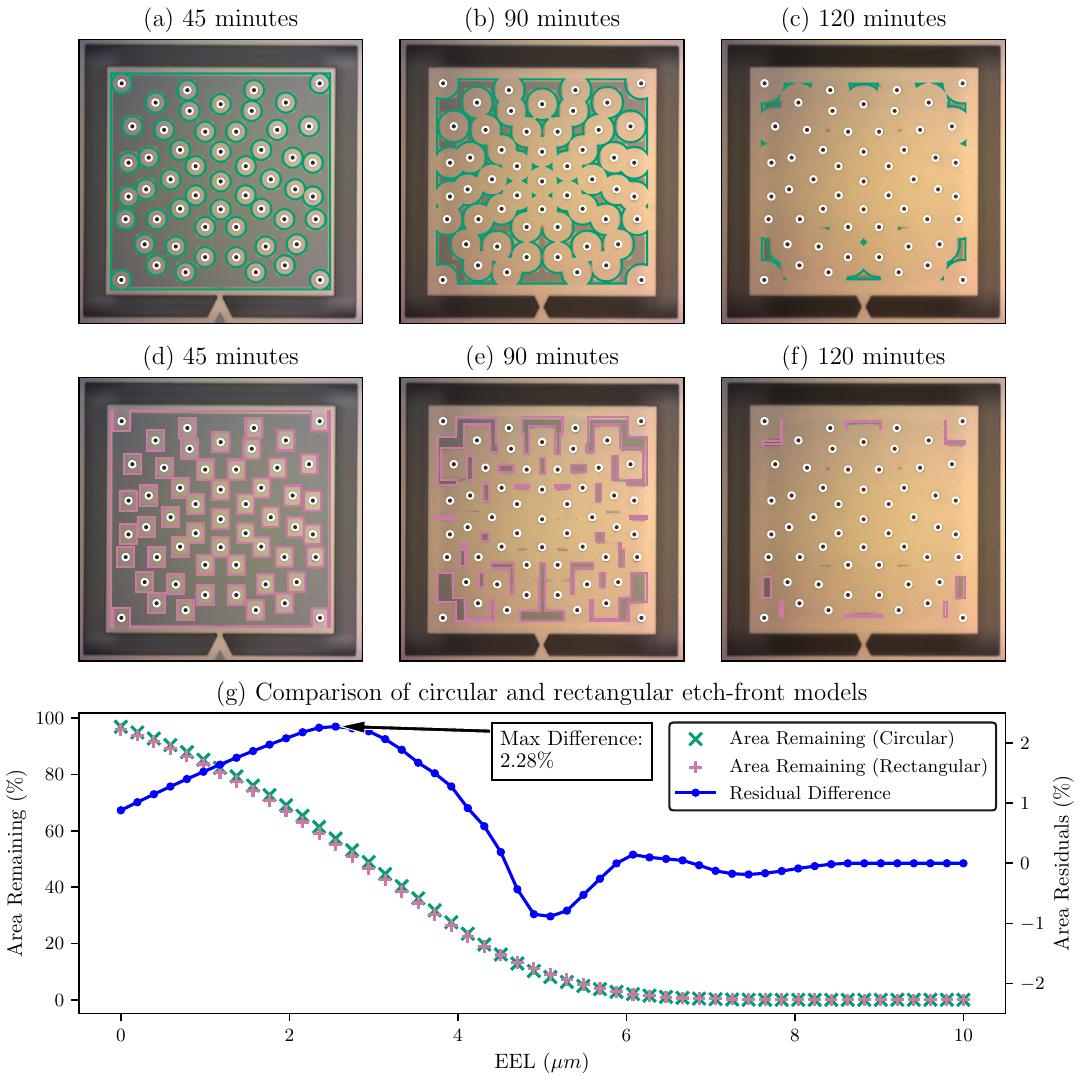}
    \caption{Validation of the circular etch-front approximation used for Effective Etch Length (EEL) calculations. Simulated etch fronts are overlaid onto a set of three microscope images of the III-V membrane release at various stages.  (a-c) Simulated membrane release using circular etch-front propagation (green circles). (d-f) Equivalent simulations using rectangular etch fronts that more closely follow the physical etch boundary (magenta squares). (g) Comparison of the remaining membrane area predicted by both models as a function of EEL. The two approaches exhibit close agreement throughout the release process, with a maximum area difference of 2.28\%, supporting the use of circular etch-front approximations for computationally efficient EEL estimation.}
    \label{fig:experimental_validation}
\end{figure}

To assess the validity of the circular approximation, numerical simulations were performed comparing circular and rectangular etch-front propagation models.  Etch fronts were calculated as expanding circular or square perimeters from the central location of each etch hole.  These profiles were then overlaid onto the experimental results presented in Fig.\ref{fig:experimental_validation}(a-f). The III-V sacrificial layer etch fronts followed a roughly square geometry with similar propagation rates for the major axes.  Figures\ref{fig:experimental_validation}(a-c) show the evolution of a calculated membrane release front using circular geometry, while Figures~\ref{fig:experimental_validation}(d-f) show the equivalent calculated under-etch progression using rectangular fronts that more closely follow the physical anisotropy of the measured etch process. The comparisons are shown at three representative stages of release corresponding to EELs of approximately 2, 5 and 10~$\mu$m.

To quantify the accuracy of the approximation, the remaining membrane area predicted by both models was calculated as a function of effective etch length, as shown in Fig.~\ref{fig:experimental_validation}(g). The area evolution predicted by the two approaches exhibits excellent agreement throughout the release process, with a maximum deviation of only 2.28\%. The largest discrepancies occur during intermediate release stages where neighbouring etch fronts begin to merge, however the resulting error remains small compared with the total membrane area evolution.

These results demonstrate that the circular etch-front propagation provides a sufficiently accurate membrane release behaviour when considering material where the etch propagation rates are consistent across major axes. In particular the 2.28\% deviation occurs when the coupon is still suspended by roughly half of the etchable area. This means that issues caused by discrepancies in the two methods would be unlikely to cause a failure mode of the structure.
 
The agreement between the two methods also highlights that this EEL extraction method should result in accurate time estimates of under-etch processes when used properly with measured etch rates. This could enable advancements in process timings for devices that need cycling between etchant solutions during the under-etch process.

The isotropic approximation therefore captures the overall release behaviour sufficiently well despite the non-circular, crystallographically defined etch fronts. Beyond predicting the release condition, control of the etch profile enables the release sequence itself to be engineered, with the membrane corners here designed to release last and thereby maintain mechanical support through to the final stages of under-etch.


\section{Conclusions}

A fabrication-aware design framework for suspended membrane structures used in transfer-printed photonic devices has been presented. The framework introduces an Effective Etch Length (EEL) to quantify membrane release directly from layout geometry, together with a Voronoi-based optimisation methodology for automated placement of etching holes across different device geometries and membrane footprints.

Critically, the framework enables membranes containing disparate photonic devices to be engineered towards a common EEL and hence a common release condition. Optical functionality is preserved through device-specific exclusion and routing zones, allowing the release structure to be optimised around the functional photonic layout. Experimental measurements of membranes containing grating couplers, Mach-Zehnder interferometers, ring resonators and spiral waveguides demonstrate closely matched under-etch progression and final release time, establishing the potential for co-release of heterogeneous device libraries within a shared fabrication process.

A device-level EEL (dEEL) metric extends this approach to photonic layouts prior to membrane generation, allowing release compatibility to be considered at the device-library level. The same geometric framework additionally enables control over the spatial progression of release, providing a means of retaining mechanical support during the under-etch of thin-film membranes.

Overall, the framework moves suspended membrane release from device-specific fabrication towards a common, designable process, providing a scalable route to automated batch fabrication of functionally diverse photonic devices for transfer printing. 

\section*{Funding}
This research was funded by EPSRC under EP/V004859/1 and EP/R03480X/1. As well as the Fraunhofer UK / RAEng Research Chair.




\section*{Disclosures}

The authors declare no conflicts of interest.



\bibliography{sample}

@article{pal2021high,
  title={High speed silicon wet anisotropic etching for applications in bulk micromachining: a review},
  author={Pal, Prem and Swarnalatha, Veerla and Rao, Avvaru Venkata Narasimha and Pandey, Ashok Kumar and Tanaka, Hiroshi and Sato, Kazuo},
  journal={Micro and Nano Systems Letters},
  volume={9},
  number={1},
  pages={4},
  year={2021},
  publisher={Springer}
}

@article{iqbal2024recent,
  title={Recent Frontiers in Anisotropic Wet Chemical Etching Techniques for Precision Surface Modification of Industrial-Grade Bulk Crystalline Silicon Wafers: Enhancing Performance in Photovoltaics and MEMS Devices},
  author={Iqbal, Sami and Guo, Xinli and Yi, Yang and Zhang, Xiao Yang and Zhang, Tong},
  journal={Silicon},
  volume={16},
  number={10},
  pages={4139--4158},
  year={2024},
  publisher={Springer}
}

@article{de2016transfer,
  title={Transfer-printing-based integration of single-mode waveguide-coupled III-V-on-silicon broadband light emitters},
  author={De Groote, Andreas and Cardile, Paolo and Subramanian, Ananth Z and Fecioru, Alin M and Bower, Christopher and Delbeke, Danae and Baets, Roel and Roelkens, G{\"u}nther},
  journal={Optics Express},
  volume={24},
  number={13},
  pages={13754--13762},
  year={2016},
  publisher={Optical Society of America}
}

@article{niels2025centimetre,
  title={Centimetre-scale micro-transfer printing to enable heterogeneous integration of thin film lithium niobate with silicon photonics},
  author={Niels, Margot and Vanackere, Tom and Vandekerckhove, Tom and Poelman, Stijn and Reep, Tom and Roelkens, G{\"u}nther and Billet, Maximilien and Kuyken, Bart},
  journal={Optical Materials Express},
  volume={15},
  number={3},
  pages={531--540},
  year={2025},
  publisher={Optica Publishing Group}
}

@inproceedings{xu_transfer_2011,
  author = {Xu, Xiaochuan and Subbaraman, Harish and Pham, Daniel and Hosseini, Amir and Lin, Xiaohui and Chen, Ray T.},
  title = {Transfer and Characterization of Silicon Nanomembrane-Based Photonic Devices on Flexible Polyimide Substrate},
  booktitle = {Optoelectronic Interconnects and Component Integration XI},
  volume = {7944},
  pages = {79440F},
  year = {2011},
  publisher = {SPIE},
  address = {San Francisco, California, USA},
  doi = {10.1117/12.876037},
  editor = {Glebov, Alexei L. and Chen, Ray T.}
}

@article{sjodin_nanomembrane_2025,
	title = {Nanomembrane Etching and Release Process for the Realization of Hybrid {InP}/Si Photonic-Crystal Surface-Emitting Lasers Using Micro-Transfer Printing},
	volume = {222},
	issn = {1862-6319},
	url = {https://onlinelibrary.wiley.com/doi/10.1002/pssa.202400693},
	doi = {10.1002/pssa.202400693},
	pages = {2400693},
	number = {21},
  journal = {physica status solidi (a)},
	publisher = {John Wiley \& Sons, Ltd},
	author = {Sjödin, Olof and Urdhwareshe, Rutvik and Koirala, Ishwor and Strömberg, Axel and Hammar, Mattias},
  year = {2025},
}

@article{guilhabert_co-integration_2026,
	title = {Co-integration of mesoporous {GaN} distributed Bragg reflectors and light-emitting diodes by transfer printing},
	volume = {51},
	issn = {0146-9592, 1539-4794},
	url = {https://opg.optica.org/abstract.cfm?URI=ol-51-4-993},
	doi = {10.1364/OL.584532},
	pages = {993},
	number = {4},
  journal = {Optics Letters},
author = {Guilhabert, Benoit and Toon, Miles and Ghosh, Saptarsi and Jevtics, Dimitars and Xia, Zhongyi and Kappers, Menno and Dawson, Martin D. and Oliver, Rachel A. and Strain, Michael J.},
  year = {2026},
}

@article{du_centroidal_1999,
	title = {Centroidal Voronoi Tessellations: Applications and Algorithms},
	volume = {41},
	url = {http://www.jstor.org/stable/2653198},
	pages = {637--676},
	number = {4},
  journal = {{SIAM} Review},
	author = {Du, Qiang and Faber, Vance and Gunzburger, Max},
  year = {1999},
	}

@article{aurenhammerVoronoiDiagramsSurvey1991a,
	title = {Voronoi diagrams—a survey of a fundamental geometric data structure},
	volume = {23},
	issn = {0360-0300},
	url = {https://dl.acm.org/doi/10.1145/116873.116880},
	doi = {10.1145/116873.116880},
	pages = {345--405},
	number = {3},
  journal = {{ACM} Computing Surveys ({CSUR})},
author = {Aurenhammer, Franz},
  year = {1991},
	}

@article{rote_computing_1991,
	title = {Computing the minimum Hausdorff distance between two point sets on a line under translation},
	volume = {38},
	issn = {0020-0190},
	url = {https://www.sciencedirect.com/science/article/pii/0020019091902338},
	doi = {10.1016/0020-0190(91)90233-8},
	pages = {123--127},
	number = {3},
  journal = {Information Processing Letters},
author = {Rote, Günter},
  year = {1991},
}

@article{du_convergence_2006,
	title = {Convergence of the Lloyd Algorithm for Computing Centroidal Voronoi Tessellations},
	volume = {44},
	issn = {0036-1429, 1095-7170},
	url = {https://epubs.siam.org/doi/10.1137/040617364},
	doi = {10.1137/040617364},
	pages = {102--119},
	number = {1},
  journal = {{SIAM} Journal on Numerical Analysis},
author = {Du, Qiang and Emelianenko, Maria and Ju, Lili},
  year = {2006},
}

@article{zhao_sacrificial_2021,
	title = {Sacrificial grid release technology: a versatile release concept for {MEMS} structures},
	volume = {31},
	issn = {0960-1317, 1361-6439},
	url = {https://iopscience.iop.org/article/10.1088/1361-6439/abe7da},
	doi = {10.1088/1361-6439/abe7da},
pages = {045013},
	number = {4},
  journal = {Journal of Micromechanics and Microengineering},
author = {Zhao, Y and Janssens, Y L and Veltkamp, H-W and De Boer, M J and Groenesteijn, J and Tas, N R and Wiegerink, R J and Lötters, J C},
  year = {2021},
	}

@article{qiao_suspended_2021,
	title = {Suspended Silicon Waveguide with Sub-Wavelength Grating Cladding for Optical {MEMS} in Mid-Infrared},
	volume = {12},
	issn = {2072-666X},
	url = {https://www.mdpi.com/2072-666X/12/11/1311},
	doi = {10.3390/mi12111311},
	pages = {1311},
	number = {11},
  journal = {Micromachines},
author = {Qiao, Qifeng and Sun, Haoyang and Liu, Xinmiao and Dong, Bowei and Xia, Ji and Lee, Chengkuo and Zhou, Guangya},
  year = {2021},
}

@article{gehl_characterization_2021,
	title = {Characterization of Suspended Membrane Waveguides towards a Photonic Atom Trap Integrated Platform},
	volume = {29},
	issn = {1094-4087},
	url = {http://arxiv.org/abs/2101.00386},
	doi = {10.1364/OE.418986},
	pages = {13129},
	number = {9},
  journal = {Optics Express},
author = {Gehl, Michael and Kindel, William and Karl, Nicholas and Orozco, Adrian and Musick, Katherine and Trotter, Douglas and Dallo, Christina and Starbuck, Andrew and Leenheer, Andrew and {DeRose}, Christopher and Biedermann, Grant and Jau, Yuan-Yu and Lee, Jongmin},
  year = {2021},
eprint = {2101.00386 [quant-ph]},
}

@inproceedings{stroganov_waveguide_2024,
	location = {Cham},
	title = {Waveguide Undercut in High-Confinement Silicon Nitride Platform for Enhanced Phase-Shifters Performance},
	isbn = {978-3-031-63378-2},
	doi = {10.1007/978-3-031-63378-2_65},
	pages = {401--404},
	booktitle = {The 25th European Conference on Integrated Optics},
	publisher = {Springer Nature Switzerland},
	author = {Stroganov, Anton and Francis, Henry and Op de Beeck, Camiel and Sacchetto, Davide and Petrovic, Ozren and Brimont, Antoine and Geiselmann, Michael},
	editor = {Witzens, Jeremy and Poon, Joyce and Zimmermann, Lars and Freude, Wolfgang},
  year = {2024},
}

@inproceedings{zhang_ingaas_2015,
	location = {Washington, {DC}, {USA}},
	title = {{InGaAs} 3D {MOSFETs} with drastically different shapes formed by anisotropic wet etching},
	isbn = {978-1-4673-9894-7},
	url = {http://ieeexplore.ieee.org/document/7409702/},
	doi = {10.1109/IEDM.2015.7409702},
	pages = {15.2.1--15.2.4},
	booktitle = {2015 {IEEE} International Electron Devices Meeting ({IEDM})},
	publisher = {{IEEE}},
	author = {Zhang, J. and Si, M. and Lou, X. B. and Wu, W. and Gordon, R. G. and Ye, P. D.},
  year = {2015},
}

@article{kelly_anisotropy_2005,
	title = {Anisotropy in the wet-etching of semiconductors},
	volume = {9},
issn = {13590286},
	url = {https://linkinghub.elsevier.com/retrieve/pii/S1359028606000283},
	doi = {10.1016/j.cossms.2006.04.003},
	pages = {84--90},
	number = {1},
  journal = {Current Opinion in Solid State and Materials Science},
author = {Kelly, John J. and Philipsen, Harold G.G.},
  year = {2005},
}

@article{boes_hybrid_2025,
	title = {Hybrid and heterogeneous integration in photonics: From physics to device applications},
	volume = {127},
	issn = {0003-6951},
	url = {https://doi.org/10.1063/5.0300643},
	doi = {10.1063/5.0300643},
pages = {130401},
	number = {13},
  journal = {Applied Physics Letters},
author = {Boes, Andreas and Strain, Michael and Chang, Lin and Nader, Nima},
  year = {2025},
	}

@article{siew_review_2021,
	title = {Review of Silicon Photonics Technology and Platform Development},
	volume = {39},
issn = {0733-8724, 1558-2213},
	url = {https://ieeexplore.ieee.org/document/9380443/},
	doi = {10.1109/JLT.2021.3066203},
	pages = {4374--4389},
	number = {13},
  journal = {Journal of Lightwave Technology},
author = {Siew, S. Y. and Li, B. and Gao, F. and Zheng, H. Y. and Zhang, W. and Guo, P. and Xie, S. W. and Song, A. and Dong, B. and Luo, L. W. and Li, C. and Luo, X. and Lo, G.-Q.},
  year = {2021},
	}

@inproceedings{dikshit_design_2023,
	title = {Design enablement methodology for silicon photonics-based photonic integrated design},
	volume = {12424},
	url = {https://www.spiedigitallibrary.org/conference-proceedings-of-spie/12424/124240D/Design-enablement-methodology-for-silicon-photonics-based-photonic-integrated-design/10.1117/12.2651445},
	doi = {10.1117/12.2651445},
	eventtitle = {Integrated Optics: Devices, Materials, and Technologies {XXVII}},
	pages = {66},
	booktitle = {Integrated Optics: Devices, Materials, and Technologies {XXVII}},
	publisher = {{SPIE}},
	author = {Dikshit, Amit and Wallner, Jin and Uddin, M. Rakib and Hossain, M. Jobayer and Mann, Javery and Begovic, Amir and Timalsina, Yukta and Carpenter, Lewis G. and Leake, Gerald and Baiocco, Christopher and {McDonough}, Colin and Fahrenkopf, Nicholas and Cotter, Chandra C. and Striemer, Christopher and Harame, David},
  year = {2023},
	}

@article{weninger_advances_2026,
	title = {Advances in waveguide to waveguide couplers for 3D integrated photonic packaging},
	volume = {15},
issn = {2047-7538},
	url = {https://www.nature.com/articles/s41377-025-02048-w},
	doi = {10.1038/s41377-025-02048-w},
	pages = {17},
	number = {1},
  journal = {Light: Science \& Applications},
publisher = {Nature Publishing Group},
	author = {Weninger, Drew and Serna, Samuel and Ranno, Luigi and Kimerling, Lionel and Agarwal, Anuradha},
  year = {2026},
}

@article{son_high-efficiency_2017,
	title = {High-efficiency broadband light coupling between optical fibers and photonic integrated circuits},
	volume = {7},
	issn = {2192-8614},
	url = {https://onlinelibrary.wiley.com/doi/abs/10.1515/nanoph-2018-0075},
	doi = {10.1515/nanoph-2018-0075},
	pages = {1845--1864},
	number = {12},
  journal = {Nanophotonics},
	author = {Son, Gyeongho and Han, Seungjun and Park, Jongwoo and Kwon, Kyungmok and Yu, Kyoungsik},
  year = {2017},
}

@inproceedings{roelkens_wafer_2008,
  author = {Roelkens, Gunther and Liu, Liu and Brouckaert, Joost and Van Campenhout, Joris and Van Laere, Frederik and Van Thourhout, Dries and Baets, Roel},
  title = {Wafer Bonding and Heterogeneous Integration: III-V/Silicon Photonics},
  booktitle = {Proceedings of the 14th European Conference on Integrated Optics (ECIO)},
  editor = {Leijtens, X. J. M.},
  pages = {87--90},
  year = {2008},
  address = {Eindhoven, The Netherlands},
  publisher = {Eindhoven University of Technology, COBRA Institute}
}

@article{roelkens_iii-vsi_2007,
	title = {{III}-V/Si photonics by die-to-wafer bonding},
	volume = {10},
issn = {13697021},
	url = {https://linkinghub.elsevier.com/retrieve/pii/S1369702107701785},
	doi = {10.1016/S1369-7021(07)70178-5},
	pages = {36--43},
	number = {7},
  journal = {Materials Today},
author = {Roelkens, G. and Van Campenhout, J. and Brouckaert, J. and Van Thourhout, D. and Baets, R. and Romeo, P. Rojo and Regreny, P. and Kazmierczak, A. and Seassal, C. and Letartre, X. and Hollinger, G. and Fedeli, J.M. and Di Cioccio, L. and Lagahe-Blanchard, C.},
  year = {2007},
}

@article{roelkens_present_2024,
	title = {Present and future of micro-transfer printing for heterogeneous photonic integrated circuits},
	volume = {9},
	issn = {2378-0967},
	url = {https://pubs.aip.org/app/article/9/1/010901/2932278/Present-and-future-of-micro-transfer-printing-for},
	doi = {10.1063/5.0181099},
	pages = {010901},
	number = {1},
  journal = {{APL} Photonics},
	author = {Roelkens, Gunther and Zhang, Jing and Bogaert, Laurens and Soltanian, Emadreza and Billet, Maximilien and Uzun, Ali and Pan, Biwei and Liu, Yang and Delli, Evangelia and Wang, Dongbo and Oliva, Valeria Bonito and Ngoc Tran, Lam Thi and Guo, Xin and Li, He and Qin, Senbiao and Akritidis, Konstantinos and Chen, Ye and Xue, Yu and Niels, Margot and Maes, Dennis and Kiewiet, Max and Reep, Tom and Vanackere, Tom and Vandekerckhove, Tom and Lufungula, Isaac Luntadila and De Witte, Jasper and Reis, Luis and Poelman, Stijn and Tan, Ying and Deng, Hong and Bogaerts, Wim and Morthier, Geert and Van Thourhout, Dries and Kuyken, Bart},
  year = {2024},
}

@incollection{corbett_transfer_2018,
	title = {Transfer Printing for Silicon Photonics},
	volume = {99},
isbn = {978-0-12-815099-3},
	url = {https://linkinghub.elsevier.com/retrieve/pii/S0080878418300231},
	doi = {10.1016/bs.semsem.2018.08.001},
	pages = {43--70},
	booktitle = {Semiconductors and Semimetals},
	publisher = {Elsevier},
	author = {Corbett, Brian and Loi, Ruggero and O’Callaghan, James and Roelkens, Gunther},
  year = {2018},
}

@article{chen_micro-transfer_2026,
	title = {Micro-Transfer Printing on Silicon Photonics: Tutorial, Recent Progress and Outlook},
	volume = {44},
issn = {0733-8724, 1558-2213},
	url = {https://ieeexplore.ieee.org/document/11501716/},
	doi = {10.1109/JLT.2026.3689409},
pages = {6825--6839},
	number = {16},
  journal = {Journal of Lightwave Technology},
author = {Chen, Ye and Akritidis, Konstantinos and Chen, Kai-Wen and De Jaeger, Lisa and De Witte, Jasper and Gamez, Arturo Fernandez and Garrido, Miquel Fausti Cherta and Kiewiet, Max and Li, He and Lin, Chupao and Matuszek, Krzystof and Nenezic, Patrick and Niels, Margot and Oliva, Valeria Bonito and Poelman, Stijn and Reep, Tom and Tran, Lam Thi Ngoc and Vanackere, Tom and Van Severen, Lucas and Withouck, Jorik and Qin, Senbiao and Wang, Dongbo and Williams, James and Xue, Yu and Atzeni, Simone and Bogaert, Laurens and Bisschop, Suzanne and Deng, Hong and Delli, Evangelia and Dieussaert, Emiel and Ekkels, Philip and Liu, Yang and {McCaughery}, Tiernan and Moerman, Arno and Iyikanat, Elif Ozceri and Papadopoulou, Athina and Pan, Biwei and Soltanian, Emadreza and Uzun, Ali and Vissers, Ewoud and Zenari, Michele and Zhai, Tingting and Zheng, Xiujun and Zhang, Jing and Bogaerts, Wim and Morthier, Geert and Van Thourhout, Dries and Billet, Maximilien and Uvin, Sarah and Kuyken, Bart and Roelkens, Gunther},
  year = {2026},
}

@article{meitl_transfer_2006,
	title = {Transfer printing by kinetic control of adhesion to an elastomeric stamp},
	volume = {5},
	issn = {1476-1122},
	url = {https://ui.adsabs.harvard.edu/abs/2006NatMa...5...33M},
	doi = {10.1038/nmat1532},
	pages = {33--38},
  journal = {Nature Materials},
	author = {Meitl, Matthew A. and Zhu, Zheng-Tao and Kumar, Vipan and Lee, Keon Jae and Feng, Xue and Huang, Yonggang Y. and Adesida, Ilesanmi and Nuzzo, Ralph G. and Rogers, John A.},
  year = {2006},
	note = {{ADS} Bibcode: 2006NatMa...5...33M},
	}

@article{kim_kinetically_2009,
	title = {Kinetically controlled, adhesiveless transfer printing using microstructured stamps},
	volume = {94},
	issn = {0003-6951, 1077-3118},
	url = {https://pubs.aip.org/apl/article/94/11/113502/336501/Kinetically-controlled-adhesiveless-transfer},
	doi = {10.1063/1.3099052},
	pages = {113502},
	number = {11},
  journal = {Applied Physics Letters},
	author = {Kim, Tae-Ho and Carlson, Andrew and Ahn, Jong-Hyun and Won, Sang Min and Wang, Shuodao and Huang, Yonggang and Rogers, John A.},
  year = {2009},
}

@article{niels_advances_2026,
	title = {Advances in Micro-Transfer Printing of Lithium Niobate Thin-Films for Silicon Photonic Devices},
	volume = {15},
	issn = {2192-8614},
	url = {https://onlinelibrary.wiley.com/doi/abs/10.1002/nap2.70042},
	doi = {10.1002/nap2.70042},
	pages = {e70042},
	number = {6},
  journal = {Nanophotonics},
	author = {Niels, Margot and Vandekerckhove, Tom and De Jaeger, Lisa and Billet, Maximilien and Kuyken, Bart},
  year = {2026},
}

@article{ocallaghan_comparison_2017,
	title = {Comparison of {InGaAs} and {InAlAs} sacrificial layers for release of {InP}-based devices},
	volume = {7},
	issn = {2159-3930},
	url = {https://opg.optica.org/abstract.cfm?URI=ome-7-12-4408},
	doi = {10.1364/OME.7.004408},
	pages = {4408},
	number = {12},
  journal = {Optical Materials Express},
author = {O’Callaghan, J. and Loi, R. and Mura, E. E. and Roycroft, B. and Trindade, A. J. and Thomas, K. and Gocalinska, A. and Pelucchi, E. and Zhang, J. and Roelkens, G. and Bower, C. A. and Corbett, B.},
  year = {2017},
}

@inproceedings{gomez_micro_nodate,
  author = {Gomez, David and Thostenson, James and Moore, Tanya and Oswalt, Kevin and Reyes, Chris and Cok, Ron and Fecioru, Alin},
  title = {Micro Transfer Printing for Micro Assembly of Heterogeneous Integrated Compound Semiconductor Components},
  booktitle = {CS MANTECH Conference Proceedings},
  year = {2022},
  organization = {CS MANTECH},
  address = {Research Triangle Park, NC, USA}
}

@article{de_jaeger_compact_2025,
	title = {Compact low-voltage lithium niobate racetrack modulator on a silicon nitride platform through micro-transfer printing},
	volume = {50},
	doi = {10.1364/OL.561544},
	pages = {4942--4945},
  journal = {Optics Letters},
author = {De Jaeger, Lisa and Vandekerckhove, Tom and Reep, Tom and Poelman, Stijn and Clemmen, Stéphane and Kuyken, Bart},
  year = {2025},
	}

@article{li_photonic_2022,
	title = {Photonic integration of lithium niobate micro-ring resonators onto silicon nitride waveguide chips by transfer-printing},
	volume = {12},
	issn = {2159-3930},
	url = {https://opg.optica.org/ome/abstract.cfm?uri=ome-12-11-4375},
	doi = {10.1364/OME.474200},
	pages = {4375--4383},
	number = {11},
  journal = {Optical Materials Express},
publisher = {Optica Publishing Group},
	author = {Li, Zhibo and Smith, Jack A. and Scullion, Mark and Wessling, Nils Kolja and {McKnight}, Loyd J. and Dawson, Martin D. and Strain, Michael J.},
  year = {2022},
}

@article{tao_single-photon_2025,
	title = {Single-Photon Detectors on Arbitrary Photonic Substrates},
	volume = {12},
issn = {2330-4022, 2330-4022},
	url = {https://pubs.acs.org/doi/10.1021/acsphotonics.5c00345},
	doi = {10.1021/acsphotonics.5c00345},
	pages = {2325--2330},
	number = {5},
  journal = {{ACS} Photonics},
author = {Tao, Max and Larocque, Hugo and Gyger, Samuel and Colangelo, Marco and Medeiros, Owen and Christen, Ian and Sattari, Hamed and Choong, Gregory and Petremand, Yves and Prieto, Ivan and Yu, Yang and Steinhauer, Stephan and Leake, Gerald L. and Coleman, Daniel J. and Ghadimi, Amir H. and Fanto, Michael L. and Zwiller, Val and Englund, Dirk and Errando-Herranz, Carlos},
  year = {2025},
}

@article{maeda_micro-transfer_2025,
  author = {Maeda, Yoshiho and Aihara, Takuma and Nishi, Hidetaka and Hiraki, Tatsurou and Fujii, Takuro and Takeda, Koji and Diamantopoulos, Nikolaos-Panteleimon and Sugiyama, Hiroki and Sato, Tomonari and Matsuo, Shinji},
  title = {Micro-transfer Printing of III-V Membrane Photonic Devices on Various Platforms},
  journal = {NTT Technical Review},
  volume = {23},
  number = {10},
  pages = {83--91},
  year = {2025},
  month = oct,
  doi = {10.53829/ntr202510ra1}
}

@inproceedings{wakeel2024tetherless,
  author = {Wakeel, Saif and Morrissey, Padraic E. and Hwang, How Yuan and O'Brien, Peter},
  title = {Demonstration of Micro-transfer Printing Thick Optical Components on Glass and Silicon Wafers},
  booktitle = {The 25th European Conference on Integrated Optics (ECIO 2024)},
  series = {Springer Proceedings in Physics},
  volume = {402},
  pages = {76--81},
  year = {2024},
  publisher = {Springer Nature Switzerland},
  doi = {10.1007/978-3-031-63378-2_14},
  isbn = {9783031633775}
}
\end{document}